\documentclass[12pt]{article}
\pdfoutput=1

\usepackage[utf8]{inputenc}
\usepackage[left=2.55cm, right=2.55cm, top=2.55cm, bottom=2.55cm]{geometry}
\usepackage{amsmath,amssymb,amsbsy,amsthm}
\usepackage{mathtools}
\usepackage{slashed}
\usepackage{xcolor}
\usepackage{graphicx}
\usepackage{url}
\usepackage{cite}
\usepackage[colorlinks=true,allcolors=darkpurple,pdfborder={0 0 0},linktocpage=false]{hyperref}
\usepackage{tabularx,booktabs}
\usepackage[labelfont=bf]{caption}
\usepackage[section]{placeins}
\usepackage{subcaption}
\usepackage[normalem]{ulem}
\usepackage{lipsum}
\usepackage{tikz}
\usepackage[compat=1.1.0]{tikz-feynman}
\tikzfeynmanset{warn luatex=false}
\tikzfeynmanset{
  every vertex/.style={dot,minimum size=0.6mm},
  small/.style={scale=0.95}
}
\usepackage{cleveref}

\definecolor{darkred}{rgb}{0.6,0,0}
\definecolor{darkpurple}{rgb}{0.5,0,0.5}
\definecolor{avblue}{rgb}{0.0, 0.0, 0.8}
\definecolor{verdemod}{RGB}{0,115,90}

\DeclarePairedDelimiter\abs{\lvert}{\rvert}

\newcommand{\eps}{\varepsilon}
\newcommand{\FN}{\mathrm{FN}}

\newcommand{\tev}{\,\mathrm{TeV}}

\newcommand{\AddrCINVESTAV}{%
  Departamento de F\'{\i}sica, Centro de Investigaci\'on y de Estudios Avanzados del I.P.N., Apartado Postal 14-740, 07000 Ciudad de M\'exico, M\'exico}

\newcommand{\AddrIFIC}{%
  Instituto de F\'{i}sica Corpuscular, CSIC-Universitat de Val\`{e}ncia, 46980 Paterna, Spain}

\newcommand{\AddrFISTEO}{%
  Departament de F\'{\i}sica Te\`{o}rica, Universitat de Val\`{e}ncia, 46100 Burjassot, Spain}

\begin{document}

\begin{center}
\vspace*{15mm}

\vspace{1cm}
{\Large \bf 
From Anarchy to Order:\\ \vspace*{0.2cm} The Case of the Zee--Babu Model
} \\
\vspace{1cm}

{\bf Isangel Toledo$^{\text{a}}$, Avelino Vicente$^{\text{b,c}}$}

\vspace*{.5cm}
 $^{(\text{a})}$ \AddrCINVESTAV \\\vspace*{.2cm} 
 $^{(\text{b})}$ \AddrIFIC \\\vspace*{.2cm} 
 $^{(\text{c})}$ \AddrFISTEO

\vspace*{.3cm}
\href{mailto:isangel.toledo@cinvestav.mx}{isangel.toledo@cinvestav.mx},
\href{mailto:avelino.vicente@ific.uv.es}{avelino.vicente@ific.uv.es}
\end{center}

\vspace*{10mm}
\begin{abstract}\noindent\normalsize
The neutrino anarchy hypothesis states that the couplings responsible for neutrino masses are random numbers drawn from a smooth probability distribution that treats all three generations equally and that the observed leptonic mixing is simply a typical draw from that distribution. We show that this hypothesis does not survive in the Zee--Babu model: the hierarchical charged lepton Yukawa couplings enter the 2-loop neutrino mass matrix twice, breaking basis independence and driving $\sin^2\theta_{23}\to1$. We then construct a Froggatt--Nielsen realization of the model, show that it performs marginally better than pure anarchy and discuss its phenomenology, dominated by $k^{\pm\pm}\to\mu^\pm\mu^\pm$ decays and charged lepton flavor violation.
\end{abstract}

\section{Introduction} \label{sec:intro}

The discovery of neutrino oscillations~\cite{Kajita:2016cak,McDonald:2016ixn} has firmly established that neutrinos are massive and that lepton flavors mix strongly. Global fits to oscillation data~\cite{deSalas:2020pgw,Esteban:2024eli,Capozzi:2025wyn} reveal two large mixing angles and a smaller but definitely nonzero reactor angle. For instance, the Valencia global fit~\cite{deSalas:2020pgw} finds $\sin^2\theta_{12}\simeq0.32$ for the solar angle, $\sin^2\theta_{23}\simeq0.43$--$0.61$ at $3\sigma$ for the atmospheric angle and $\sin^2\theta_{13}\simeq0.022$ for the reactor angle, while the two mass-squared differences display a moderate hierarchy, $r = \Delta m^2_{21}/|\Delta m^2_{31}|\simeq0.03$. These are the values adopted throughout this work. While this work was being completed, an updated version of this global fit appeared~\cite{Beccaria:2026uzw}, which does not modify the qualitative picture of leptonic mixing described above. This pattern stands in sharp contrast with the quark sector, where the Cabibbo--Kobayashi--Maskawa (CKM) matrix is nearly diagonal and the quark masses span several orders of magnitude. Explaining both the tiny scale of neutrino masses and the distinctive structure of the Pontecorvo--Maki--Nakagawa--Sakata (PMNS) matrix remains one of the central open questions in particle physics.

Two broad and philosophically opposite approaches have been pursued to account for the observed leptonic flavor structure. The first one invokes an underlying organizing principle: a flavor symmetry. Non-Abelian discrete symmetries, such as $A_4$, $S_4$ or $\Delta(27)$, have been extensively employed to impose specific textures in the mass matrices, including vanishing entries or relations among them, leading to large mixing angles~\cite{Altarelli:2010gt,King:2013eh}. Alternatively, Abelian horizontal symmetries realized through the Froggatt--Nielsen (FN) mechanism~\cite{Froggatt:1978nt} provide an economical framework to generate hierarchical mass ratios via powers of a small symmetry-breaking parameter. While symmetry-based constructions can be highly predictive, the vast landscape of viable groups, representations and charge assignments raises the question of whether a flavor symmetry is truly necessary in the neutrino sector.

The second approach is the \emph{neutrino anarchy} hypothesis, introduced by Hall, Murayama and Weiner~\cite{Hall:1999sn} and further developed in Refs.~\cite{Haba:2000be,deGouvea:2003xe,deGouvea:2012ac,Lu:2014cla}. Under anarchy, no symmetry distinguishes the three lepton generations, and the entries of the neutrino mass matrix, or of the fundamental couplings that generate it, are drawn as structureless $\mathcal{O}(1)$ random numbers from a basis-independent probability distribution. Since the PMNS matrix is an element of the compact group $U(3)$, basis independence uniquely selects the invariant Haar measure as its distribution. Remarkably, the Haar measure favors $\mathcal{O}(1)$ mixing angles while assigning a substantial probability to a moderately small reactor angle, so that the observed PMNS parameters are statistically compatible with a typical random draw.

However, Nature does not provide a fundamental Majorana mass matrix $\mathcal{M}_\nu$ directly. Instead, $\mathcal{M}_\nu$ emerges from a concrete mechanism of neutrino mass generation. Among the most compelling alternatives to the high-scale tree-level seesaw are radiative neutrino mass models, in which neutrino masses are forbidden at tree level and arise only through quantum loops~\cite{Cai:2017jrq}. Loop suppression naturally explains the smallness of neutrino masses while allowing the new states to lie close to the TeV scale, where they can be directly probed at colliders and in charged lepton flavor violation (cLFV) experiments. A benchmark example of this class is the minimal 2-loop Zee--Babu model~\cite{Cheng:1980qt,Zee:1985id,Babu:1988ki}, which extends the Standard Model (SM) with just a singly charged scalar singlet, $h^\pm$, and a doubly charged scalar singlet, $k^{\pm\pm}$.

In this paper we address a simple question: \emph{does the neutrino anarchy hypothesis survive in the Zee--Babu model?} We show that randomizing the fundamental Zee--Babu Yukawa couplings $f$ and $g$ does \emph{not} reproduce the Haar measure on $U(3)$. Since the 2-loop neutrino mass matrix involves a double insertion of the charged lepton Yukawa matrix $Y$, the physical hierarchy $y_e\ll y_\mu\ll y_\tau$ acts as a fixed structure in flavor space that explicitly breaks $U(3)$ flavor covariance. Combined with the antisymmetry of $f$, the resulting dominance of the $\tau$ flavor drives $U_{\tau3}\to0$, pushing the atmospheric mixing angle to $\sin^2\theta_{23}\to1$ and distorting the distributions of $\sin^2\theta_{12}$ and $\sin^2\theta_{13}$.

Reproducing the observed atmospheric mixing in the Zee--Babu model requires a strong hierarchy in the couplings of the doubly charged scalar, $g_{\tau\tau}/g_{\mu\mu}\sim(m_\mu/m_\tau)^2$. Such a hierarchy is unnatural under anarchy and points instead to an underlying flavor symmetry. We therefore move from anarchy to order by constructing an explicit $U(1)_\FN$ Froggatt--Nielsen realization of the Zee--Babu model. We show that a simple charge assignment accounts for the charged lepton mass hierarchy, leads to the required cancellation of the powers of $\eps$ in the $\mu\tau$ block of the neutrino mass matrix, and yields neutrino masses of the correct size for TeV-scale charged scalars without fine-tuning. We then quantify the statistical performance of this Zee--Babu--Froggatt--Nielsen (ZB--FN) framework against pure anarchy, both with and without imposing the observed mass-squared ratio $r$ and the physical charged lepton masses. We find that, overall, the ZB--FN framework performs marginally better than pure anarchy in reproducing the observed neutrino oscillation parameters. Finally, we study the phenomenological consequences of the ZB--FN model at the LHC and in cLFV searches.

The rest of the paper is organized as follows. In Section~\ref{sec:ZB} we review the Zee--Babu model and introduce the notion of a propagation map. Section~\ref{sec:anarchy} presents the formal foundations of the neutrino anarchy hypothesis, including basis-independent measures and the Haar measure on $U(3)$. In Section~\ref{sec:ZBanarchy} we test anarchy in the Zee--Babu model and show, analytically and numerically, how the charged lepton mass hierarchy breaks flavor covariance and spoils the Haar predictions. Section~\ref{sec:FN} introduces our $U(1)_\FN$ Froggatt--Nielsen realization of the Zee--Babu model, derives its lepton and scalar mass spectra and compares its statistical predictions with those of pure anarchy. The collider and cLFV phenomenology of the ZB--FN model is analyzed in Section~\ref{sec:pheno}. Finally, we summarize our conclusions in Section~\ref{sec:conclusions}.

\section{The Zee--Babu model}
\label{sec:ZB}

The Zee--Babu model~\cite{Cheng:1980qt,Zee:1985id,Babu:1988ki} (see also refs.~\cite{Babu:2002uu,AristizabalSierra:2006gb,Nebot:2007bc,Herrero-Garcia:2014hfa,Schmidt:2014zoa}) extends the SM with just two electrically-charged $SU(2)_L$-singlet scalar fields, $h^{\pm}$ and $k^{\pm\pm}$, with hypercharges\footnote{We adopt the convention $Q=T_3+Y$.} $\pm1$ and $\pm2$, respectively. In the lepton sector, the Yukawa couplings are
\begin{align}
\label{eq:OzeebabuY}
\mathcal{L}_Y=Y\,\overline{L}\,e_R\,H+g\,k^{++}\,\overline{e^c_R}\,e_R+f\,h^{+}\,\overline{L^c}\,i\sigma_2 L+\text{h.c.} \, ,
\end{align}
where $H$ denotes the SM Higgs doublet. Due to Fermi statistics, the matrix $f$ is antisymmetric in flavor space, whereas $g$ is symmetric. The scalar potential involving $H$, $h^{\pm}$ and $k^{\pm\pm}$ reads
\begin{align}
\label{eq:OzeebabuV}
    V=&\,m_H^2 H^\dagger H+m_h^2 \abs{h}^2 +m_k^2 \abs{k}^2+\lambda_H \left(H^\dagger H\right)^2+\lambda_h \abs{h}^4+\lambda_k \abs{k}^4+\lambda_{hk} \abs{h}^2\abs{k}^2 \nonumber \\
    &+\lambda_{hH}\left(H^\dagger H\right)\abs{h}^2+\lambda_{kH}\left(H^\dagger H\right)\abs{k}^2+\left(\mu\, h^+h^+k^{--}+\text{h.c.}\right) \, .
\end{align}

\begin{figure}[t!]
\centering
\includegraphics[width=0.75\textwidth]{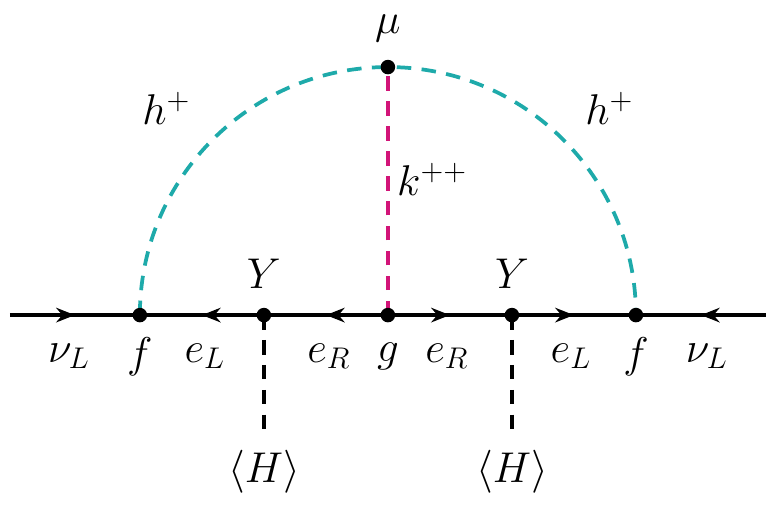}
\caption{2-loop diagram responsible for neutrino mass generation in the Zee--Babu model.}
\label{fig:OzeebabuNu}
\end{figure}

Electroweak symmetry breaking takes place as in the SM, with $\langle H \rangle = \frac{v}{\sqrt{2}}$ the vacuum expectation value (VEV) of the SM Higgs doublet. The resulting charged lepton mass matrix is
\begin{align}
    m_\ell=\frac{v}{\sqrt{2}}\begin{pmatrix}
    y_e & 0 & 0\\
    0 & y_\mu & 0\\
    0 & 0 & y_\tau
    \end{pmatrix} \, .
\end{align}
Neutrino masses require the simultaneous presence of the couplings $Y$, $f$, $g$ and $\mu$: if any of them vanishes, the lepton-number charges can be reassigned in such a way that a global $U(1)$ symmetry is preserved. Indeed, if lepton number $-2$ is assigned to both $h^+$ and $k^{++}$, all terms in the Lagrangian conserve lepton number (and, likewise, $B-L$), with the sole exception of the trilinear coupling $\mu$. Lepton number is therefore explicitly broken. The lowest-order contribution to neutrino masses involving the four relevant couplings arises at the 2-loop level, through the Feynman diagram depicted in Fig.~\ref{fig:OzeebabuNu}. The resulting Majorana neutrino mass matrix is\footnote{Throughout this paper, Greek indices ($\alpha,\beta,\dots$) denote the flavor of the light neutrinos, that is, the free indices of $\mathcal{M}_\nu$, while Latin indices ($a,b,\dots$) denote internal flavor indices, which are summed over when repeated.}~\cite{Babu:2002uu,Nebot:2007bc}
\begin{align}
\label{eq:ZeeBabuGen}
    \left(\mathcal{M}_\nu\right)_{\alpha\beta}=16\,\mu\, f_{\alpha a}\,m_a\, g_{ab}^*\, I_{ab}\,m_b\, f_{\beta b} \, ,
\end{align}
where $I_{ab}$ is a 2-loop integral~\cite{McDonald:2003zj}. Since $m_a$ and $m_b$ are charged lepton masses, and are therefore necessarily much smaller than the masses of the charged scalars, this integral takes the much simpler approximate form~\cite{Nebot:2007bc}
\begin{align}
\label{eq:IzeebabuO}
I_{ab}\approx \, &\frac{1}{\left(16\pi^2\right)^2}\frac{1}{M^2}\frac{\pi^2}{3}\tilde{I}(x), & M=&\max{(M_h,M_k)} \, ,
\end{align}
where $x=M_k^2/M_h^2$ and $\tilde{I}(x)$ is a function of the ratio of the scalar masses, given by
\begin{align}
\label{eq:ItildezeebabuO}
\tilde{I}(x)= \begin{cases}
1+\dfrac{3}{\pi^2}\left(\log^2{x}-1\right) & \text{for } x\gg1 \, , \\[2ex]
1 & \text{for } x\to0 \, .
\end{cases}
\end{align}
Within this approximation, the neutrino mass matrix can be written directly in terms of the Yukawa matrices $f$, $g$ and $Y$~\cite{Herrero-Garcia:2014hfa}:
\begin{align}
    \label{eq:MnuapproxzeebabuO}
    \mathcal{M}_\nu=\frac{v^2\mu}{48\pi^2M^2}\,\tilde{I}\,\left(f \, Yg^\dagger Y^Tf^T\right).
\end{align}
An important consequence of the antisymmetry of the $3\times3$ matrix $f$ is that $\det f=0$, which in turn implies $\det\mathcal{M}_\nu=0$. The model therefore makes a definite prediction: one of the neutrinos remains massless.

The Majorana neutrino mass matrix $\mathcal{M}_\nu$ is a complex symmetric $3\times3$ matrix. By the Takagi decomposition, any such matrix can be written as
\begin{align}
    \label{eq:TakagiMajorana}
    \mathcal{M}_\nu=U^* D\, U^\dagger \, ,
\end{align}
where $D=\text{diag}(m_1,m_2,m_3)$ is the diagonal matrix of singular values of $\mathcal{M}_\nu$ and $U$ is a unitary matrix. In the basis in which the charged lepton mass matrix is diagonal, $U$ is the Pontecorvo--Maki--Nakagawa--Sakata (PMNS) leptonic mixing matrix.

For the discussion below, it is useful to note that the structure of the Zee--Babu neutrino mass matrix can be summarized as $f \Lambda f^T$, where $\Lambda$ depends on the internal masses through the loop function. More generally, the light neutrino mass matrix is obtained from the fundamental couplings of a model through a model-specific function that we call the \textbf{propagation map}, $\mathcal{F}\left(\lbrace f,Y_a,M_x,\dots\rbrace\right)$.

In order to confront the model with experiment, the neutrino oscillation data must be related to the parameters of the model. This is essentially achieved by inverting the propagation map, that is, by expressing the fundamental couplings in terms of the measured neutrino masses and mixing angles. General expressions of this type, valid for any Majorana neutrino mass model and hence also for the Zee--Babu model, are provided by the master parametrization~\cite{Cordero-Carrion:2018xre,Cordero-Carrion:2019qtu}, which gives the Yukawa matrices in terms of neutrino oscillation data. An alternative approach is offered by the extended Casas--Ibarra parametrization~\cite{Herrero-Brocal:2025zpb,Herrero-Garcia:2025aox}, which generalizes the pioneering work of Casas and Ibarra~\cite{Casas:2001sr}. However, a certain structure in the Yukawa matrices may be necessary in order to accommodate the data. The conventional approach to obtain such a structure relies on a flavor symmetry (often a non-Abelian discrete group), which dictates a pattern of vanishing or related entries in the mass matrix, that is, an ordered texture, and which can also generate large mixing. These models are very predictive, but the space of possible models is vast, which raises the question of whether this is the only way to explain the patterns observed in neutrino physics. Anarchy is the opposite approach.

\section{The anarchy hypothesis}
\label{sec:anarchy}

The alternative to order is anarchy. In this opposite view, due to Hall, Murayama and Weiner~\cite{Hall:1999sn} (see also Refs.~\cite{Haba:2000be,deGouvea:2003xe,deGouvea:2012ac}), there is no flavor symmetry and no fundamental distinction among the three generations. The matrices from which the mass matrix is built are then structureless, with random entries of $\mathcal{O}(1)$. More precisely, the \textbf{anarchy hypothesis} states that the leptonic mass matrix, or rather the matrices from which it is built, is drawn from a smooth probability distribution that treats all three generations equally, and that the observed parameters are a typical draw from that distribution.

Nature has no fundamental $\mathcal{M}_\nu$: a concrete model postulates a set of fundamental couplings and $\mathcal{M}_\nu$ is derived from them. Anarchy is therefore a statement about the building blocks. The procedure consists in randomizing these fundamental parameters and then propagating them to $\mathcal{M}_\nu$ through the propagation map.

In the Zee--Babu model, this requires randomizing the couplings $f$ and $g$, and the propagation map in Eq.~\eqref{eq:ZeeBabuGen} then transfers this randomness to the mass matrix $\mathcal{M}_\nu$. Note that randomizing the couplings induces, through $\mathcal{F}$, a distribution on $\mathcal{M}_\nu$ that in general differs from the one obtained by randomizing $\mathcal{M}_\nu$ directly.

Let $A$ be a random matrix, for instance one of the building blocks. In order to make predictions under the anarchy hypothesis, we must specify the probability with which its elements $A_{ij}$ are drawn. This probability density defines the \textbf{measure}, a probability distribution $p(A)\,dA$ on the space of the matrix $A$, treated as a random variable, where $dA$ is the flat volume element
\begin{align}
\label{eq:flatvolumeMeasure}
dA=\prod_{(ij)\,\text{indep.}} d\left(\text{Re}\,A_{ij}\right) d\left(\text{Im}\,A_{ij}\right),
\end{align}
with the product running over the independent entries of $A$. The canonical anarchic choice is the Gaussian measure,
\begin{equation*}
p(A)\propto\exp\lbrace {-\text{Tr}\left(A^\dagger A\right)}\rbrace .
\end{equation*}

By construction, the three lepton doublets carry no intrinsic labels: any unitary relabeling $\nu_\alpha\to V_{\alpha\beta}\nu_\beta$, with $V\in U(3)$, describes exactly the same physics. We focus on Majorana neutrinos, for which the relabeling acts on the mass matrix as $\mathcal{M}_\nu\to V\mathcal{M}_\nu V^T$. This transformation leaves the singular values, and hence the physical neutrino masses, unchanged. This leads to the notion of basis independence: a measure is \textbf{basis independent} if it assigns the same probability to $\mathcal{M}_\nu$ and to every relabeled matrix $V \mathcal{M}_\nu V^T$, for all $V\in U(3)$. In other words, no generation is special: democracy among the three families is the invariance of the measure under flavor rotations.

Using the Takagi decomposition, $\mathcal{M}_\nu=U^* D U^\dagger$, a flavor rotation left-multiplies the mixing matrix, $U\to V^* U$, while leaving the masses in $D$ completely untouched, since
\begin{align}
\label{eq:reshuffles}
\mathcal{M}_\nu\to V \mathcal{M}_\nu V^T=(V^*U)^* D\, (V^* U)^\dagger.
\end{align}
Recall that, throughout this discussion, $V$ is an element of the compact group $U(3)$. A key result concerning measures on compact groups is that there exists a unique probability measure that is invariant under group multiplication, known as the \textbf{Haar measure}.

Once a parametrization of $U(3)$ is fixed, its invariant Haar measure can be written explicitly. Since the PMNS matrix can be parametrized in terms of three mixing angles ($\theta_{12}$, $\theta_{23}$ and $\theta_{13}$), one Dirac CP phase $\delta$ and two Majorana phases $\eta_1$ and $\eta_2$, the Haar measure takes the form~\cite{Haba:2000be,deGouvea:2003xe}
\begin{align} \label{eq:Haar}
  d\mu_{\text{Haar}}\propto ds_{12}^2\, dc_{13}^4\, ds_{23}^2\, d\delta\, d\eta_1\, d\eta_2 \, ,
\end{align}
with $s_{ij}\equiv\sin\theta_{ij}$ and $c_{ij}\equiv\cos\theta_{ij}$. Therefore, under the Haar measure, $\sin^2\theta_{12}$ and $\sin^2\theta_{23}$ are uniformly distributed, with their median at $0.5$. The reactor angle behaves differently: since the measure is flat in $c_{13}^4$, the probability density of $s\equiv\sin^2\theta_{13}$ is
\begin{align}
\label{eq:Haartheta13}
p(s)=2(1-s) \, ,
\end{align}
which favors small values of $\theta_{13}$. Consequently, $\theta_{13}$ tends to be the smallest of the three mixing angles, although not a tiny one.

These results do not depend on the details of the chosen measure. Any basis-independent measure treats all flavor rotations equally, and on a compact group such as $U(3)$ there is only one way to do so: the Haar measure. Therefore, regardless of how the random matrices are drawn, the mixing matrix is always distributed according to the Haar measure, and the predictions for the mixing angles discussed above are universal. The neutrino masses behave differently: they take values in the non-compact space $\mathbb{R}^3_{\geq0}$, where no such unique choice exists, so their distribution does depend on the measure. Finally, the universality of the mixing predictions holds only as long as basis independence is preserved. If some fixed matrix acts on the flavor indices, it singles out particular directions in flavor space, and the mixing angles are no longer distributed according to the Haar measure but are shaped by that fixed structure. As we will see in the next section, this is precisely what happens in the Zee--Babu model.

\section{Anarchy or symmetry in the Zee--Babu model?}
\label{sec:ZBanarchy}

\begin{figure}[t!]
    \centering

    \begin{subfigure}[t!]{0.47\textwidth}
        \centering
        \includegraphics[width=\textwidth]{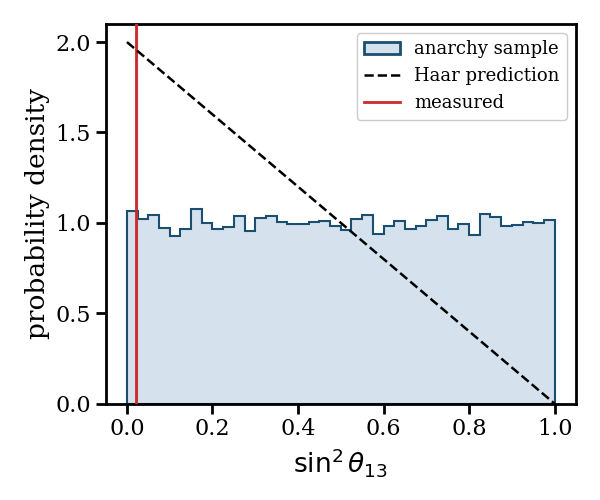}
        \caption{$\sin^2\theta_{13}$ distribution.}
        \label{fig:theta13}
    \end{subfigure}
    \hfill
    \begin{subfigure}[t!]{0.47\textwidth}
        \centering
        \includegraphics[width=\textwidth]{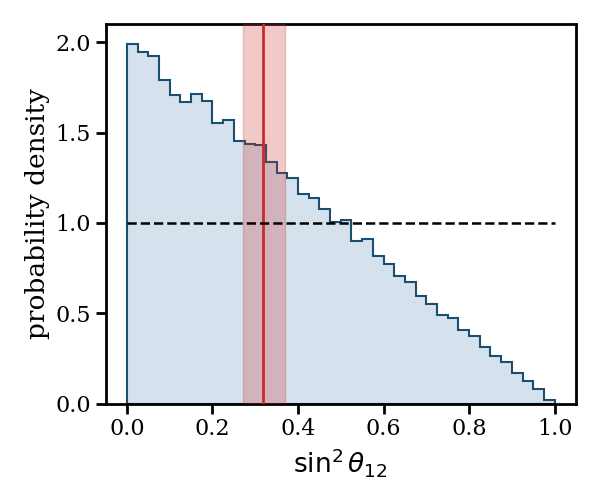}
        \caption{$\sin^2 \theta_{12}$ distribution.}
        \label{fig:theta12}
    \end{subfigure}

    \vspace{0.5cm}

    \begin{subfigure}[t!]{0.47\textwidth}
        \centering
        \includegraphics[width=\textwidth]{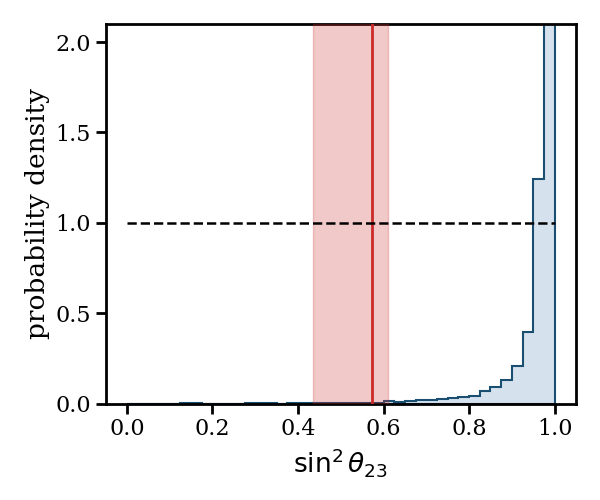}
        \caption{$\sin^2 \theta_{23}$ distribution.}
        \label{fig:theta23}
    \end{subfigure}

    \caption{Distributions of the leptonic mixing angles in the anarchic Zee--Babu model. The histograms show the numerical sample ($3\times10^4$ complex symmetric Gaussian matrices for $g$ and antisymmetric ones for $f$), while the dashed curves are the analytic Haar predictions ($\sin^2\theta_{12}$ and $\sin^2\theta_{23}$ uniform, $\sin^2{\theta_{13}}$ following $2(1-s)$). The red line and band indicate the measured value and its $3\sigma$ range~\cite{deSalas:2020pgw}.
    \label{fig:MixingAnglesZBOriginal}}
\end{figure}

We now examine the anarchy hypothesis in the Zee--Babu model. We start from Eq.~\eqref{eq:ZeeBabuGen}, or equivalently Eq.~\eqref{eq:MnuapproxzeebabuO}, together with the Lagrangian in Eq.~\eqref{eq:OzeebabuY}. Since $f$ couples two left-handed lepton doublets, it transforms as
\begin{align}
\label{eq:fcongruence}
f^\prime=V f\, V^T \, , \qquad \text{that is,} \qquad f^\prime_{\alpha\beta}=V_{\alpha k}\,f_{kl}\,V_{\beta l} \, ,
\end{align}
Using Eq.~\eqref{eq:fcongruence}, the transformed neutrino mass matrix $\mathcal{M}_\nu^\prime$ becomes
\begin{align}
\label{eq:MnuprimeZeebabu}
    \left(\mathcal{M}_\nu^\prime\right)_{\alpha\beta}\propto& \, f^\prime_{\alpha a}\, Y_{ab}\, g_{cb}^*\, Y_{dc}\, f^\prime_{\beta d}\nonumber\\
    =&\left(V_{\alpha k}f_{kl}V_{al}\right) Y_{ab}\, g_{cb}^*\, Y_{dc}\left(V_{\beta m}f_{mn}V_{dn}\right)\nonumber\\
    =&\,V_{\alpha k}\left[ f_{kl}\left(V^TY\right)_{lb}\,g_{cb}^* \left(V^TY\right)_{nc}\,f_{mn} \right]\left(V^T\right)_{m\beta} \, .
\end{align}
If the expression in square brackets were equal to $\mathcal{M}_\nu$, Eq.~\eqref{eq:MnuprimeZeebabu} would read $\mathcal{M}_\nu^\prime=V\mathcal{M}_\nu V^T$. Rotating the random coupling $f$, whose Gaussian distribution is unaffected by the rotation, would then be equivalent to rotating $\mathcal{M}_\nu$, exactly as required by basis independence. However, the rotation also reaches the charged lepton Yukawa matrix, which appears in the combination $V^TY$. Unlike $f$ and $g$, the matrix $Y$ is not a random coupling: its entries are fixed by the measured charged lepton masses. A flavor rotation thus moves the random couplings but not this fixed structure, the distribution of $\mathcal{M}_\nu$ is no longer invariant, and the mixing angles cannot follow the Haar measure. Basis independence would only be recovered if $Y$ were proportional to the identity, so that the rotation could be absorbed into $g$, or if $Y$ were itself an anarchic random matrix. Neither option is realized in the Zee--Babu model, where $Y$ is determined by the strongly hierarchical charged lepton masses, $y_e\ll y_\mu\ll y_\tau$.

Figure~\ref{fig:MixingAnglesZBOriginal} shows the case of a diagonal $Y$. As can be seen in Fig.~\ref{fig:theta13}, the anarchic sample of $\sin^2\theta_{13}$ is uniform over the interval $[0,1]$, whereas, if the Zee--Babu model were anarchic, the distribution would follow the Haar prediction $p(s)=2(1-s)$, also displayed in the figure. Similarly, the invariant Haar measure predicts uniform distributions in $[0,1]$ for both $\sin^2\theta_{12}$ and $\sin^2\theta_{23}$ (see Figs.~\ref{fig:theta12} and \ref{fig:theta23}). This prediction fails in the Zee--Babu model: the $\sin^2\theta_{12}$ distribution is decreasing, while the $\sin^2\theta_{23}$ distribution collapses to 1, the exact opposite of the Haar prediction. Finally, the double insertion of the charged lepton Yukawa coupling in the Zee--Babu loop leads to the dominance of the tau flavor, which singles out the tau direction as a preferred axis. This double insertion drives $U_{\tau3}\to0$, so that the atmospheric mixing angle is pushed to its maximum value, $\sin^2\theta_{23}\to1$. The physical hierarchy of the charged lepton masses thus deforms the Haar prediction for the mixing angles.

In summary, the neutrino anarchy hypothesis does not survive in the Zee--Babu model: even if the couplings $f$ and $g$ are completely random, the hierarchy of the charged lepton masses imprints a definite structure on the leptonic mixing, which is incompatible with the observed pattern.

\section{From randomness to a flavor model}
\label{sec:FN}

As shown in the previous section, the anarchy hypothesis does not hold in the Zee--Babu model. Implementing a flavor model is therefore an attractive alternative to explain neutrino data.

Non-Abelian discrete symmetries are very effective at imposing texture zeros and are highly predictive, but they do not naturally generate hierarchies. A well-known mechanism to generate hierarchies is the Froggatt--Nielsen mechanism~\cite{Froggatt:1978nt}, based on a $U(1)_{\FN}$ flavor symmetry. In the following, we present our model and study its implications.

\subsection{A Froggatt--Nielsen model}

Large atmospheric mixing in the Zee--Babu model requires
\begin{equation} \label{eq:ghier}
\frac{g_{\tau\tau}}{g_{\mu\mu}} \sim \left( \frac{m_\mu}{m_\tau} \right)^2 \, .
\end{equation}
Such a large hierarchy is not expected in a fully anarchic approach and must therefore originate from some underlying flavor structure. We present here a realization based on a global $U(1)$ Froggatt--Nielsen symmetry, $U(1)_\FN$, in which the couplings of the doubly charged scalar $k^{++}$ display precisely the hierarchy in Eq.~\eqref{eq:ghier}.

In order to construct a Zee--Babu model with Froggatt--Nielsen symmetry (ZB--FN), we extend the SM particle content with the $SU(2)_L$-singlet scalars of the Zee--Babu model, $h^+$ and $k^{++}$, and with an SM-singlet flavon $\sigma$ that breaks the flavor symmetry $U(1)_\FN$, with $\langle\sigma\rangle/\Lambda\equiv\eps$. The field content of the model and the corresponding quantum numbers are given in Table~\ref{tab:charges}.

\begin{table}[h]
\centering
\begin{tabular}{lccccc}
\toprule
Field & $SU(3)_c$ & $SU(2)_L$ & $U(1)_Y$ & $L$ & $U(1)_\FN$\\
\midrule
$L_e,L_\mu,L_\tau$ & $\mathbf 1$ & $\mathbf 2$ & $-1/2$ & $1$ & $(1,0,0)$\\
$e_{Re},e_{R\mu},e_{R\tau}$ & $\mathbf 1$ & $\mathbf 1$ & $-1$ & $1$ & $(13,-2,0)$\\
\midrule
$H$ & $\mathbf 1$ & $\mathbf 2$ & $1/2$ & $0$ & $-3$\\
$\sigma$ & $\mathbf 1$ & $\mathbf 1$ & $0$ & $0$ & $-1$\\
$h^+$ & $\mathbf 1$ & $\mathbf 1$ & $1$ & $-2$ & $+1$\\
$k^{++}$ & $\mathbf 1$ & $\mathbf 1$ & $2$ & $-2$ & $+4$\\
\bottomrule
\end{tabular}
\caption{Field content and quantum numbers in the Zee--Babu model with Froggatt--Nielsen symmetry.
\label{tab:charges}
}
\end{table}

\subsubsection*{Lagrangian}

An operator $\mathcal O$ with charge $Q_{\mathcal O}$ under $U(1)_\FN$ appears multiplied by $(\sigma/\Lambda)^{Q_{\mathcal O}}$ if $Q_{\mathcal O}>0$, and by $(\sigma^*/\Lambda)^{|Q_{\mathcal O}|}$ if $Q_{\mathcal O}<0$. The effective coefficient is therefore $\hat c\,\eps^{|Q_{\mathcal O}|}$, with $\hat c=\mathcal{O}(1)$. The Yukawa Lagrangian of the model reads
\begin{equation}
  \begin{aligned}
    -\mathcal L_Y =\;& \sum_{a,b}\hat Y_{ab}\,\eps^{n^y_{ab}}\,\bar L_a H e_{Rb}
    +\sum_{a,b}\hat f_{ab}\,\eps^{n^f_{ab}}\,\overline{L^c_a}\,i\sigma_2 L_b\,h^+
    +\sum_{a,b}\hat g_{ab}\,\eps^{n^g_{ab}}\,\overline{e^c_{Ra}}\,e_{Rb}\,k^{++}+\text{h.c.} \, ,
\end{aligned}
\label{eq:LY}
\end{equation}
with $\hat f_{ab}=-\hat f_{ba}$ and $\hat g_{ab}=\hat g_{ba}$. The sums run over all flavor indices, and the exponents $n^y_{ab}$, $n^f_{ab}$ and $n^g_{ab}$ are defined as
\begin{equation}
n^y_{ab}=|-q_{L_a}+q_H+q_{e_b}| \, ,\qquad
n^f_{ab}=|q_{L_a}+q_{L_b}+q_h| \, ,\qquad
n^g_{ab}=|q_{e_a}+q_{e_b}+q_k| \, .
\end{equation}
With rows and columns ordered as $(e,\mu,\tau)$, they are given by
\begin{equation}
n^y=\begin{pmatrix}9&6&4\\10&5&3\\10&5&3\end{pmatrix} \, ,\qquad
n^f=\begin{pmatrix}\text{--}&2&2\\2&\text{--}&1\\2&1&\text{--}\end{pmatrix} \, ,\qquad
n^g=\begin{pmatrix}30&15&17\\15&0&2\\17&2&4\end{pmatrix} \, .
\end{equation}
The scalar potential contains the terms
\begin{equation}
\begin{aligned}
V \supset\;& m_h^2|h^+|^2 + m_k^2|k^{++}|^2 + \lambda_h|h^+|^4 + \lambda_k|k^{++}|^4 + \lambda_{hk}|h^+|^2|k^{++}|^2\\
&+ \lambda_{hH}|H|^2|h^+|^2 + \lambda_{kH}|H|^2|k^{++}|^2 + \big(\hat\mu\,\eps^{n^\mu}\,M\; h^+h^+k^{--}+\text{h.c.}\big)\\
&- m_\sigma^2|\sigma|^2 + \lambda_\sigma|\sigma|^4 + \lambda_{\sigma H}|\sigma|^2|H|^2 + \lambda_{\sigma h}|\sigma|^2|h^+|^2 + \lambda_{\sigma k}|\sigma|^2|k^{++}|^2 ,
\end{aligned}
\label{eq:V}
\end{equation}
where $n^\mu=|2q_h-q_k|=2$ and $M$ denotes the common mass scale of the charged scalars. The trilinear term has charge $2q_h-q_k=-2$ and is therefore accompanied by $(\sigma^*/\Lambda)^2$.

\subsubsection*{Lepton mass matrices}

\paragraph{Charged leptons.} With rows $(L_e,L_\mu,L_\tau)$ and columns $(e_{Re},e_{R\mu},e_{R\tau})$, the charged lepton mass matrix is
\begin{equation}
M_\ell=\frac{v}{\sqrt2}\begin{pmatrix}
\hat Y\,\eps^{9}&\hat Y\,\eps^{6}&\hat Y\,\eps^{4}\\
\hat Y\,\eps^{10}&\hat Y\,\eps^{5}&\hat Y\,\eps^{3}\\
\hat Y\,\eps^{10}&\hat Y\,\eps^{5}&\hat Y\,\eps^{3}
\end{pmatrix},
\qquad m_e:m_\mu:m_\tau\sim(\eps^{9},\eps^{5},\eps^{3})\,\frac{v}{\sqrt2}.
\end{equation}
For $\eps=0.244\simeq\sqrt{m_\mu/m_\tau}$, this gives $(0.53\,\mathrm{MeV},\,0.15\,\mathrm{GeV},\,2.5\,\mathrm{GeV})$, within an $\mathcal{O}(1)$ factor of the physical values and without any small coefficient. The left-handed rotation angles are $\theta^\ell_{\mu\tau}=\mathcal{O}(1)$ and $\theta^\ell_{e\mu}\sim\theta^\ell_{e\tau}\sim\eps$, whereas the right-handed ones are small.

\paragraph{Zee--Babu couplings.} The couplings of the Zee--Babu scalars take the form
\begin{equation}
f=\begin{pmatrix}0&\hat f_{e\mu}\eps^2&\hat f_{e\tau}\eps^2\\ -\hat f_{e\mu}\eps^2&0&\hat f_{\mu\tau}\eps\\ -\hat f_{e\tau}\eps^2&-\hat f_{\mu\tau}\eps&0\end{pmatrix},
\qquad
g=\begin{pmatrix}\hat g_{ee}\eps^{30}&\hat g_{e\mu}\eps^{15}&\hat g_{e\tau}\eps^{17}\\ \cdot&\hat g_{\mu\mu}&\hat g_{\mu\tau}\eps^{2}\\ \cdot&\cdot&\hat g_{\tau\tau}\eps^{4}\end{pmatrix},
\qquad \mu=\hat\mu\,\eps^{2}M .
\end{equation}

\paragraph{Neutrinos.} In the combination entering the neutrino mass matrix, the powers of $\eps$ cancel throughout the $\mu\tau$ block:
\begin{equation}
M_\ell\,g^*\,M_\ell^T\;\sim\;\eps^{10}\,\frac{v^2}{2}\begin{pmatrix}\eps^2&\eps&\eps\\ \eps&1&1\\ \eps&1&1\end{pmatrix}.
\end{equation}
Inserting this result into the Zee--Babu neutrino mass matrix, one finds
\begin{equation}
\mathcal M_\nu\sim m_0\begin{pmatrix}\eps^2&\eps&\eps\\ \eps&1&1\\ \eps&1&1\end{pmatrix},
\qquad
m_0\simeq16\,\hat\mu\,\eps^{14}\,\frac{v^2}{2}\,M\,I ,
\end{equation}
that is,
\begin{equation}
  m_0\approx 0.1\,\mathrm{eV}\times \frac{1\tev}{M}\times \text{product of }\mathcal{O}(1)\text{ coefficients} \, ,
\end{equation}
where we have used $I\simeq(16\pi^2)^{-2}(\pi^2/3)\,\tilde I/M^2$, with $\tilde I\simeq0.6$ for comparable masses. The matrix has rank~2 (because $\det f=0$), so the lightest neutrino is massless. The leptonic mixing matrix is $U_{\rm PMNS}=U_\ell^\dagger U_\nu$, where $U_\ell$ is the left-handed rotation that diagonalizes $M_\ell$. The scalar mass scale required to reproduce $\sqrt{\Delta m^2_{31}}\simeq0.05$~eV lies at the TeV scale, with no additional small parameter, thanks to the Froggatt--Nielsen suppression.

\subsubsection*{Scalar mass matrices}

After symmetry breaking, we expand the neutral scalar fields as
\begin{align}
H=&\begin{pmatrix}
H_c^+\\
\frac{1}{\sqrt{2}}\left(v_H+\rho_H+i\eta_H\right)
\end{pmatrix}, & \sigma=&\frac{1}{\sqrt{2}}\left(v_\sigma+\rho_\sigma+i\eta_{\sigma}\right).
\end{align}
The tadpole equations are
\begin{align}
\label{eq:tadpole}
    \frac{\partial V}{\partial v_H} =& \, m_H^2\,v_H+\lambda_H v_H^3+\frac{1}{2}\lambda_{\sigma H}v_\sigma^2 v_H = 0 \, ,\\
    \frac{\partial V}{\partial v_\sigma} =& \, -m_\sigma^2\,v_\sigma+\lambda_\sigma v_\sigma^3+\frac{1}{2}\lambda_{\sigma H}v_H^2 v_\sigma = 0 \, .
\end{align}
The squared mass of the doubly charged scalar $k^{++}$ is
\begin{align}
    \label{eq:Mk++sq}
    M_k^2=m_k^2+\frac{1}{2}\lambda_{kH}v_H^2+\frac{1}{2}\lambda_{\sigma k}v_\sigma^2 \, ,
\end{align}
and, similarly, that of $h^+$ is
\begin{align}
    \label{eq:Mh+sq}
    M_h^2=m_h^2+\frac{1}{2}\lambda_{hH}v_H^2+\frac{1}{2}\lambda_{\sigma h}v_\sigma^2 \, .
\end{align}

In the CP-even scalar sector, the electrically neutral fields $\rho_H$ and $\rho_\sigma$ mix after spontaneous symmetry breaking, with squared mass matrix
\begin{align}
    \label{massmatrixCPeven}
    M_0^2=\begin{pmatrix}
        2\lambda_Hv_H^2 & \lambda_{\sigma H}v_\sigma v_H\\
        \lambda_{\sigma H} v_\sigma v_H & 2\lambda_\sigma v_\sigma^2
    \end{pmatrix}.
\end{align}
This matrix is diagonalized by introducing the physical states
\begin{align}
    \label{eq:rotationCPeven}
    \begin{pmatrix}
        \phi\\
        s
    \end{pmatrix}=\begin{pmatrix}
        \cos{\alpha} & \sin{\alpha}\\
        -\sin{\alpha} & \cos{\alpha}
    \end{pmatrix}\begin{pmatrix}
        \rho_H\\
        \rho_\sigma
    \end{pmatrix},
\end{align}
with mixing angle
\begin{align}
    \label{eq:mixingangle}
    \tan(2\alpha)=\frac{\lambda_{\sigma H}v_\sigma v_H}{\lambda_\sigma v_\sigma^2-\lambda_H v_H^2},
\end{align}
and masses
\begin{align}
    \label{eq:massesCPeven}
    M_\phi^2=&\lambda_Hv_H^2+\lambda_\sigma v_\sigma^2-\sqrt{\left(v_H^2\lambda_H-v_\sigma^2\lambda_\sigma\right)^2+v_H^2v_\sigma^2\lambda_{\sigma H}^2} \, ,\\
    M_s^2=&\lambda_Hv_H^2+\lambda_\sigma v_\sigma^2+\sqrt{\left(v_H^2\lambda_H-v_\sigma^2\lambda_\sigma\right)^2+v_H^2v_\sigma^2\lambda_{\sigma H}^2} \, .
\end{align}
The lighter neutral CP-even state $\phi$ is identified with the SM Higgs boson.

\subsubsection{Testing the Zee--Babu model under Froggatt--Nielsen}

By construction, the $U(1)_{\FN}$ charges have been chosen so that the powers of $\eps$ set the entries of $M_\ell$ at the correct orders of magnitude, $m_e:m_\mu:m_\tau\sim(\eps^{9},\eps^{5},\eps^{3})\,v/\sqrt2$. Consequently, the probability density of the charged lepton masses is naturally concentrated around the physical values, up to $\mathcal{O}(1)$ factors and without fine-tuning. In our numerical analysis, the $\mathcal{O}(1)$ coefficients $\hat Y_{ab}$, $\hat f_{ab}$ and $\hat g_{ab}$ are drawn as independent complex Gaussian random numbers, and we generate $N=10^7$  random samples. For pure anarchy, the neutrino mass matrix is drawn from the Gaussian measure introduced in Section~\ref{sec:anarchy}.

We now focus on the following question: given that the original Zee--Babu model by itself breaks the Haar measure, and hence the anarchy hypothesis, what is the probability that ZB--FN reproduces the three mixing angles simultaneously within their $3\sigma$ ranges? Equivalently, how well are the mixing angles reproduced in this flavor model compared to pure anarchy, that is, the anarchy hypothesis without any underlying mechanism or model?

We will consider two cases: a random $M_\ell$ matrix (case A) and an $M_\ell$ matrix fitted to the charged lepton masses (case B).

\subsubsection*{Case A: random $\boldsymbol{M_\ell}$}

For the moment, we do not fit $M_\ell$, but allow for random $\mathcal{O}(1)$ coefficients. This treats all the $\mathcal{O}(1)$ coefficients of the model, including those of $M_\ell$, as random numbers, in the same way as the couplings are randomized under the anarchy hypothesis, so that the comparison with pure anarchy probes only the effect of the FN flavor structure on the leptonic mixing.

\begin{figure}[ht!]
    \centering
    \includegraphics[width=\linewidth]{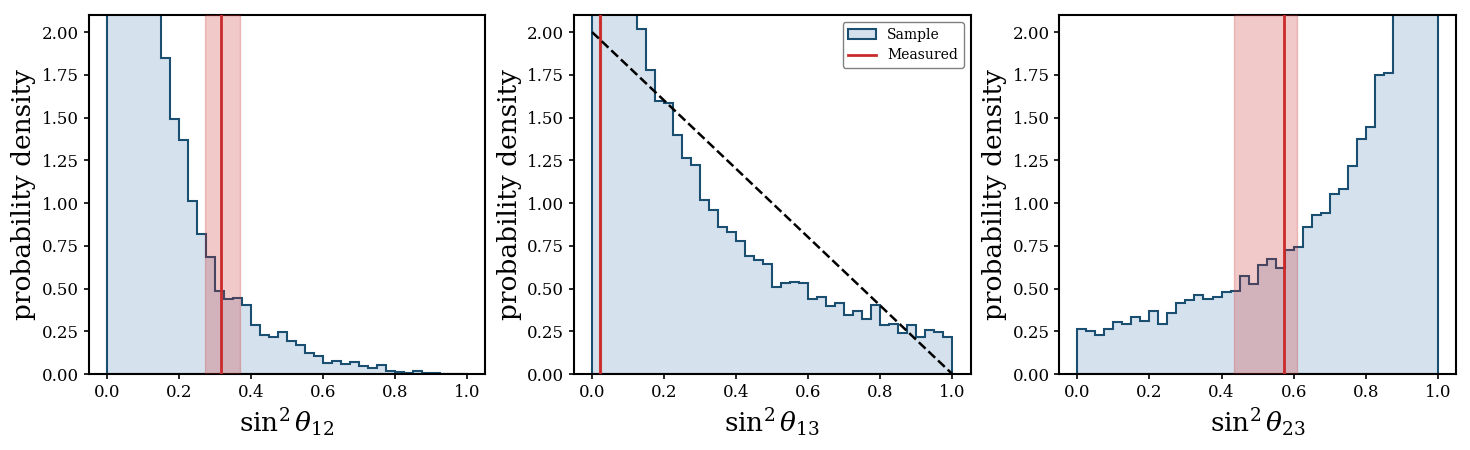}
    \caption{Distributions of $\sin^2\theta_{12}$, $\sin^2\theta_{13}$ and $\sin^2\theta_{23}$ in the ZB--FN model with random $M_\ell$ (case A). The dashed line in the central panel is the Haar prediction $p(s)=2(1-s)$.
    \label{fig:MlNofit-Mixing}}
\end{figure}

Figure~\ref{fig:MlNofit-Mixing} illustrates the behavior of ZB--FN when $M_\ell$ is kept as a random matrix. In contrast to the anarchic Zee--Babu model, the $U(1)_{\FN}$ flavor symmetry is able to accommodate the three mixing angles of the PMNS matrix. The observed value of $s_{12}^2$ (within $3\sigma$) lies in a region of moderate probability, and the same holds for $s_{23}^2$. For $s_{13}^2$, the probability of obtaining moderately small values is naturally high. Although the distribution does not reproduce the Haar prediction of the compact group $U(3)$, it represents a significant improvement over the anarchic Zee--Babu model.

In contrast, for pure anarchy (without any model or mechanism), the probability of reproducing the three mixing angles within $3\sigma$ is $0.01376\%$, which reflects the compact geometry of the Haar measure on the PMNS mixing angles. For ZB--FN, the probability is $\sim0.005\%$. Pure anarchy is thus about 2.8 times more likely than ZB--FN. The reason is that, in anarchy, the Haar measure distributes the probability density uniformly and isotropically over the compact group, and the observed angles, which do not lie at the edges, fall naturally within the bulk of the Haar volume. ZB--FN breaks the Haar measure and, as shown in Fig.~\ref{fig:MlNofit-Mixing}, the resulting texture pushes $s_{12}^2$ toward 0 and $s_{23}^2$ toward 1. By deforming the flat distributions and shifting their peaks toward the edges, it reduces the number of events in which all mixing angles simultaneously fall within their $3\sigma$ ranges from 1376 to 499.

It is important to recall that the anarchy hypothesis rests on the Haar measure of $U(3)$ and not on $\mathbb{R}_{\geq0}$, which is non-compact ($r\in\mathbb{R}_{\geq0}$). Therefore, in the cases above we have not taken into account the observed value of $r$, since we have considered only the mixing structure in each case.

When the $3\sigma$ limits on $r$ are also imposed, the probability obviously decreases in both cases, since four constraints must now be satisfied simultaneously. However, once the ratio is included, the ZB--FN probability is $\sim0.00022\%$, whereas that of pure anarchy is $0.00006\%$, much lower than for ZB--FN. Unlike the mixing angles, the distribution of $r$ is not fixed by the Haar measure, and it depends on the measure chosen. As shown in Fig.~\ref{fig:rdist}, pure anarchy with the Gaussian measure leads to a distribution that peaks at $r\sim0.3$--$0.4$, about an order of magnitude above the observed value, which lies in its lower tail. In contrast, the ZB--FN distribution of $r$ is spread over several orders of magnitude, with its maximum at $r\sim10^{-2}$--$10^{-1}$, close to the observed value. ZB--FN is therefore preferred over pure anarchy when all the neutrino oscillation observables are taken into account. We have checked that these conclusions do not change when the $\mathcal{O}(1)$ coefficients are drawn with flat moduli in $[0.5,2]$ and random phases, as in Ref.~\cite{Altarelli:2012ia}.

\begin{figure}[ht!]
    \centering
    \begin{subfigure}[b]{0.48\textwidth}
        \centering
        \includegraphics[width=\textwidth]{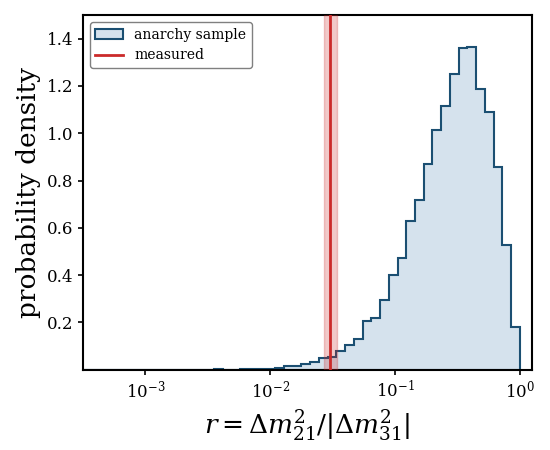}
        \caption{}
        \label{fig:r_anarchy}
    \end{subfigure}
    \hfill
    \begin{subfigure}[b]{0.48\textwidth}
        \centering
        \includegraphics[width=\textwidth]{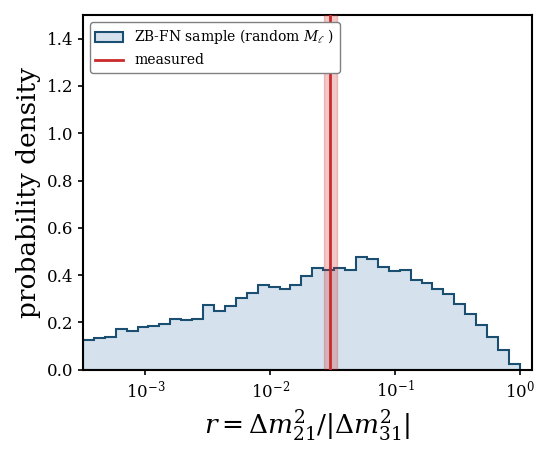}
        \caption{}
        \label{fig:r_mlnofit}
    \end{subfigure}
    \caption{Distribution of $\log_{10} r$, with $r=\Delta m^2_{21}/|\Delta m^2_{31}|$, for (a) pure anarchy and (b) the ZB--FN model with random $M_\ell$ (case A). The vertical red line and band indicate the measured value and its $3\sigma$ range~\cite{deSalas:2020pgw}.
\label{fig:rdist}}
    \label{fig:rdist}
\end{figure}

\subsubsection*{Case B: $\boldsymbol{M_\ell}$ fitted to the charged lepton masses}

\begin{figure}[ht!]
    \centering
    \includegraphics[width=\linewidth]{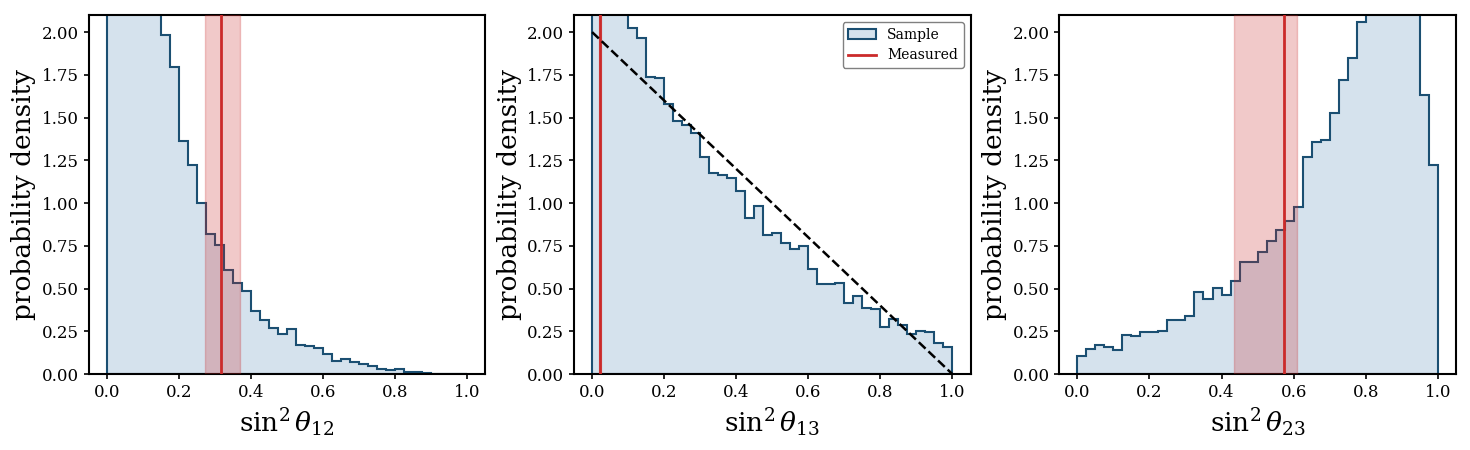}
    \caption{Same as Fig.~\ref{fig:MlNofit-Mixing}, but with $M_\ell$ constrained to reproduce the observed charged lepton masses (case B).}
    \label{fig:MlFit}
\end{figure}

In pure anarchy, the charged lepton mass matrix is assumed to be diagonal. In our $U(1)_{\FN}$ model, however, $M_\ell$ is non-diagonal, while the charged lepton masses are known with high precision. We therefore require $M_\ell$ to reproduce the observed charged lepton masses. With this requirement, the probability for ZB--FN is $0.00001\%$, much lower than in case A, in which $M_\ell$ is random. In fact, it is about 6 times smaller than for pure anarchy.

Figure~\ref{fig:MlFit} shows that the distributions of $s_{12}^2$ and $s_{23}^2$ are pushed toward the edges more strongly than in case A. Nevertheless, in both cases the observed values of the solar and atmospheric mixing angles lie in regions where the probability density is reasonably large. The central panel of Fig.~\ref{fig:MlFit} shows the distribution of $s_{13}^2$, which is close to the Haar prediction $p(s)=2(1-s)$, although this need not be the case in general.

\section{Phenomenological implications}
\label{sec:pheno}

The $U(1)_\FN$ symmetry not only shapes the leptonic mixing pattern, but also fixes the hierarchy among the couplings of the new charged scalars to the different lepton flavors. As a result, the ZB--FN model makes definite predictions for the decays of the doubly charged scalar and for charged lepton flavor violating processes, which differ qualitatively from those of the generic Zee--Babu model. In this Section we discuss these predictions and the resulting constraints on the masses of $h^\pm$ and $k^{\pm\pm}$.

The numerical results presented in this section have been obtained with {\tt HEPmate}~\cite{HEPmate}, an AI-based assistant that automates the phenomenological analysis of models beyond the SM by chaining standard high-energy physics codes. The Zee--Babu model has been implemented in {\tt SARAH}~\cite{Staub:2008uz,Staub:2013tta,Staub:2015kfa}, which has been used to generate a {\tt SPheno} module~\cite{Porod:2003um,Porod:2011nf}. The mass spectrum, the decays of the charged scalars and the rates of lepton flavor violating processes have been computed with {\tt SPheno}, using the {\tt FlavorKit} functionality~\cite{Porod:2014xia} for the latter. The 3-body decays $\ell_a\to\ell_b\ell_c\ell_d$ have been computed with an effective field theory approach: the heavy scalars have been integrated out at one loop with {\tt Matchete}~\cite{Fuentes-Martin:2022jrf}, the resulting Wilson coefficients have been run down to low energies with {\tt DsixTools}~\cite{Celis:2017hod,Fuentes-Martin:2020zaz} and the observables have been evaluated with {\tt flavio}~\cite{Straub:2018kue}. In all cases, the input parameters have been chosen to reproduce the neutrino oscillation data, using the master parametrization~\cite{Cordero-Carrion:2018xre,Cordero-Carrion:2019qtu}.

\subsection{Decays of $\boldsymbol{k^{\pm\pm}}$ into leptons}

The partial decay width of $k^{\pm\pm}$ into a pair of same-sign charged leptons is~\cite{Nebot:2007bc}
\begin{align}
    \label{eq:KintoLep}
    \Gamma(k^{\pm\pm}\to\ell_a^{\pm}\ell_b^{\pm})=\frac{\abs{g_{ab}}^2}{4\pi(1+\delta_{ab})}\,M_k \, .
\end{align}
Owing to the powers of $\eps$, $g_{\mu\mu}\sim\eps^0$ is the dominant coupling. Hence, the dominant decay channel is $k^{\pm\pm}\to\mu^\pm\mu^\pm$, with $\text{BR}(k^{\pm\pm}\to\mu^\pm\mu^\pm)\sim99\%$.

The literature often assumes $M_k>2M_h$, since in this regime the cascade decay can dominate over the leptonic channels, as in the original Zee--Babu model. The width of the cascade decay is
\begin{align}
\label{eq:CascadeWidth}
\Gamma(k^{\pm\pm}\to h^\pm h^\pm)=\frac{\mu^2}{8\pi M_k}\sqrt{1-\frac{4M_h^2}{M_k^2}} \, ,
\end{align}
so that, in the original Zee--Babu model,
\begin{align*}
\frac{\Gamma(k\to hh)}{\Gamma (k\to\ell\ell)}\propto \left(\frac{\mu}{M_k}\right)^2\gg1 \, ,
\end{align*}
and the dilepton channels are suppressed.

In the ZB--FN model, instead, $\mu=\hat{\mu}\eps^2M$, where $M=\max(M_h,M_k)= M_k$, since $M_k>2M_h$. Then
\begin{align*}
    \Gamma(k^{\pm\pm}\to h^\pm h^\pm)=\frac{\hat{\mu}^2\eps^4 M_k}{8\pi}\sqrt{1-\frac{4M_h^2}{M_k^2}} \, ,
\end{align*}
while
\begin{align*}
    \Gamma(k^{\pm\pm}\to\mu^\pm\mu^\pm)=\frac{M_k}{8\pi}\abs{\hat{g}_{\mu\mu}}^2 \, .
\end{align*}
Combining these two expressions, one finds
\begin{align*}
    \frac{\Gamma(k^{\pm\pm}\to h^\pm h^\pm)}{\Gamma(k^{\pm\pm}\to\mu^\pm\mu^\pm)}=\frac{\hat{\mu}^2\eps^4}{\abs{\hat{g}_{\mu\mu}}^2}\sqrt{1-\frac{4M_h^2}{M_k^2}} \, .
\end{align*}
Using $\eps\simeq0.244$ and $\hat{\mu}\sim\hat{g}_{\mu\mu}\sim\mathcal{O}(1)$, we obtain
\begin{align*}
\frac{\Gamma(k\to hh)}{\Gamma (k\to\ell\ell)}\sim 3.54\times10^{-3}\ll1 \, .
\end{align*}
This shows that, contrary to the original Zee--Babu model, the assumption $M_k>2M_h$ does not make the $k\to h h$ channel dominant. In the ZB--FN model, this ratio is suppressed by more than two orders of magnitude, so the doubly charged scalar cannot evade same-sign dilepton searches at the LHC. Consequently, the branching ratio of pair-produced doubly charged scalars into four muons is approximately
\begin{align*}
    \text{BR}(k^{++} k^{--}\to \mu^+\mu^+\mu^-\mu^-)\sim99\% \, ,
\end{align*}
which implies that the mass of $k^{\pm\pm}$ must lie close to the TeV scale~\cite{ATLAS:2022pbd}:
\begin{align*}
    M_k\gtrsim 900~\text{GeV} \, .
\end{align*}
This bound was derived assuming equal branching ratios into all lepton flavors and is therefore conservative for the ZB--FN model, in which $k^{\pm\pm}$ decays almost exclusively into $\mu^\pm\mu^\pm$.

\begin{figure}[t!]
    \centering
    \begin{subfigure}[t]{0.49\textwidth}
        \centering
        \includegraphics[width=\textwidth]{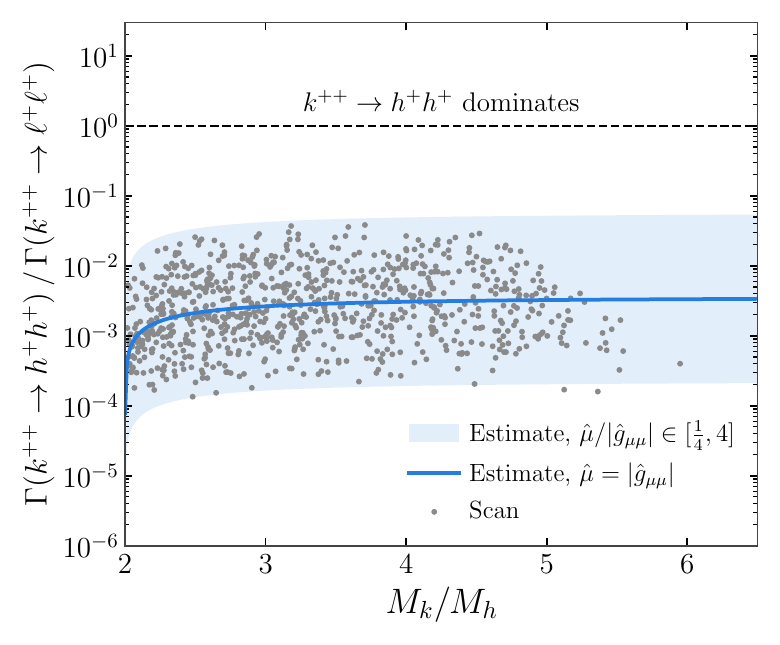}
        \caption{}
        \label{fig:k_ratio}
    \end{subfigure}
    \hfill
    \begin{subfigure}[t]{0.49\textwidth}
        \centering
        \includegraphics[width=\textwidth]{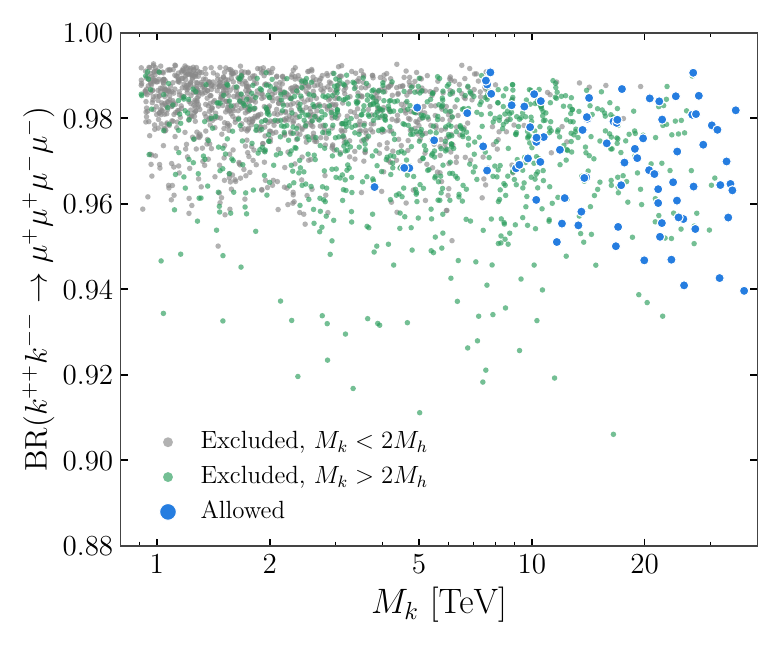}
        \caption{}
        \label{fig:k_4mu}
    \end{subfigure}
    \caption{Decays of the doubly charged scalar in the ZB--FN model. (a) Ratio $\Gamma(k^{++}\to h^+h^+)/\Gamma(k^{++}\to\ell^+\ell^+)$ as a function of $M_k/M_h$, for the points of the scan in which the cascade decay is kinematically open. The solid line and the shaded band show the analytic estimate discussed in the text, while the dashed line indicates the value above which $k^{++}\to h^+h^+$ would dominate. (b) Branching ratio of pair-produced doubly charged scalars into four muons as a function of $M_k$. Blue points satisfy all the lepton flavor violation and collider constraints, whereas gray (green) points are excluded and have $M_k<2M_h$ ($M_k>2M_h$).
    \label{fig:kdecays}}
\end{figure}

These analytic expectations are confirmed by our numerical scan, as shown in Fig.~\ref{fig:kdecays}. Figure~\ref{fig:k_ratio} displays the ratio $\Gamma(k^{++}\to h^+h^+)/\Gamma(k^{++}\to\ell^+\ell^+)$ for all the points in which the cascade decay is kinematically open, $M_k>2M_h$. In all of them, this ratio lies between two and four orders of magnitude below 1, with a median value of $\sim2\times10^{-3}$ and a maximum of $\sim4\times10^{-2}$, in good agreement with the estimate $\hat\mu^2\eps^4/|\hat g_{\mu\mu}|^2\sqrt{1-4M_h^2/M_k^2}$. Therefore, in contrast to the original Zee--Babu model, opening the cascade channel never makes it dominant. As a consequence, the doubly charged scalar decays almost exclusively into same-sign muon pairs, and the signal of pair-produced $k^{\pm\pm}$ at the LHC consists of four muons. This is shown in Fig.~\ref{fig:k_4mu}. The observable $\text{BR}(k^{++}k^{--}\to\mu^+\mu^+\mu^-\mu^-)$ ranges between $0.91$ and $0.99$ in the whole scan, and between $0.94$ and $0.99$ for the points allowed by all constraints, regardless of whether the cascade channel is open or not.

\subsection{Lepton flavor violation}

Lepton flavor violation constitutes a stringent experimental probe in many neutrino mass models. We now consider several LFV processes in the context of the ZB--FN model.

\subsubsection*{The process $\boldsymbol{\mu\to e\gamma}$}

\begin{figure}[t!]
    \centering
    \includegraphics[width=0.6\textwidth]{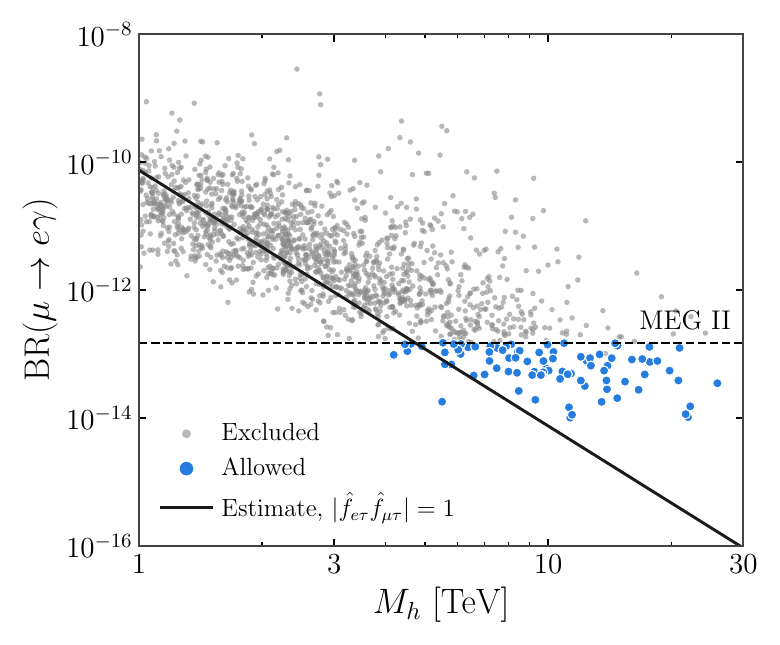}
    \caption{$\text{BR}(\mu\to e\gamma)$ as a function of $M_h$ in the ZB--FN model. Blue points satisfy all current cLFV bounds, while gray points are excluded by at least one of them. The solid line is the estimate derived in the text, with the $\mathcal{O}(1)$ coefficients set to one, and the dashed line indicates the current MEG~II bound~\cite{MEGII:2025gzr}.
    \label{fig:LFV_meg}}
\end{figure}

In the original Zee--Babu model, $k^{\pm\pm}$ is severely constrained by the process $\mu\to e\gamma$. The situation is different in ZB--FN. The branching ratio for $\ell_a^-\to\ell_b^-\gamma$ is given by~\cite{Nebot:2007bc}
\begin{align*}
    \text{BR}(\ell_a^-\to\ell_b^-\gamma)=R_a^{b\gamma}\times\text{BR}(\ell_a^-\to\ell_b^-\nu\overline{\nu}) \, ,
\end{align*}
where
\begin{align*}
    R_a^{b\gamma}=\frac{\alpha}{48\pi G_F^2}\left(\left\lvert\frac{(f^\dagger f)_{ab}}{M_h^2}\right\rvert^2 + 16\left\lvert \frac{(g^\dagger g)_{ab}}{M_k^2} \right\rvert^2\right).
\end{align*}
In our construction,
\begin{align*}
    (g^\dagger g)_{e\mu}=&\,\eps^{45}\hat{g}_{ee}^*\hat{g}_{e\mu}+\eps^{15}\hat{g}_{e\mu}^*\hat{g}_{\mu\mu}+\eps^{19}\hat{g}_{e\tau}^*\hat{g}_{\tau\mu}\sim\eps^{15} \, ,\\
    (f^\dagger f)_{e\mu}=&\,\eps^3 \hat f_{e\tau}^*\hat f_{\mu\tau} \, .
\end{align*}
Term by term, this gives
\begin{align*}
    \left\lvert\frac{(f^\dagger f)_{e\mu}}{M_h^2}\right\rvert^2 =&\,\frac{\eps^6 \abs{\hat f_{e\tau}\hat f_{\mu\tau}}^2}{M_h^4}\sim\frac{\eps^6}{M_h^4} \, ,\\
    \left\lvert \frac{(g^\dagger g)_{e\mu}}{M_k^2} \right\rvert^2=&\,\frac{\eps^{30}\abs{\hat g_{e\mu}\hat g_{\mu\mu}}^2}{M_k^4}\sim\frac{\eps^{30}}{M_k^4} \, .
\end{align*}
The $\mu\to e\gamma$ branching ratio is therefore dominated by the $h^+$ contribution, and the experimental bound~\cite{MEGII:2025gzr} implies
\begin{align*}
    1.5\times10^{-13}>\text{BR}(\mu\to e\gamma)\simeq R_{\mu}^{e\gamma}\sim\frac{\alpha}{48\pi G_F^2}\left(\frac{\eps^6}{M_h^4}+16\,\frac{\eps^{30}}{M_k^4}\right)\simeq\frac{\alpha}{48\pi G_F^2}\,\frac{\eps^6}{M_h^4} \, .
\end{align*}
Hence,
\begin{align*}
    M_h^4>5.0\times10^{14}~\text{GeV}^4 \quad \Longrightarrow \quad M_h\gtrsim 4.7~\text{TeV} \, .
\end{align*}

This estimate is confirmed by our numerical scan. Out of the 1592 points of our sample with $M_h,M_k>1$~TeV, all of which reproduce the observed neutrino oscillation data, only 88 satisfy all current cLFV bounds. As shown in Fig.~\ref{fig:LFV_meg}, $\mu\to e\gamma$ is by far the most constraining process: it excludes about $94\%$ of the points and, for most of them, it is the only bound that is violated. The branching ratio follows the expected $M_h^{-4}$ scaling, with a spread around the estimate induced by the random $\mathcal{O}(1)$ coefficients. Finally, all the allowed points have $M_h\gtrsim4.2$~TeV, in good agreement with the bound derived above.

\subsubsection*{The process $\boldsymbol{\mu\to 3e}$}

At tree level, the branching ratio for $\ell_a^-\to\ell_b^-\ell_c^+\ell_d^-$ is given by $\text{BR}(\ell_a^-\to\ell_b^-\ell_c^+\ell_d^-)=R_a^{bcd}\times\text{BR}(\ell_a^-\to\ell_b^-\nu\overline{\nu})$, with~\cite{Nebot:2007bc}
\begin{align*}
    R_a^{bcd}=\frac{1}{2(1+\delta_{cd})\,G_F^2}\left\lvert \frac{g_{ab}\,g_{cd}^*}{M_k^2} \right\rvert^2 \, .
\end{align*}
For $\mu\to3e$, the relevant product of couplings is $g_{\mu e}g_{ee}\sim\eps^{15}\eps^{30}=\eps^{45}$. The tree-level contribution is therefore negligible, and the dominant contribution arises at the 1-loop level. In this case, assuming that dipole operators dominate, a good approximation is~\cite{Kuno:1999jp}
\begin{align*}
    \text{BR}(\mu\to3e)\simeq\frac{\alpha}{3\pi}\left(\ln{\frac{m_\mu^2}{m_e^2}}-3\right)\times\text{BR}\left(\mu\to e\gamma\right) \, .
\end{align*}
Using the results above, we find
\begin{align*}
    \text{BR}(\mu\to3e)\sim\frac{\alpha^2}{144\pi^2 G_F^2}\left(\ln{\frac{m_\mu^2}{m_e^2}}-3\right)\frac{\eps^6}{M_h^4} \, ,
\end{align*}
which is not negligible

\begin{figure}[t!]
    \centering
    \includegraphics[width=0.6\textwidth]{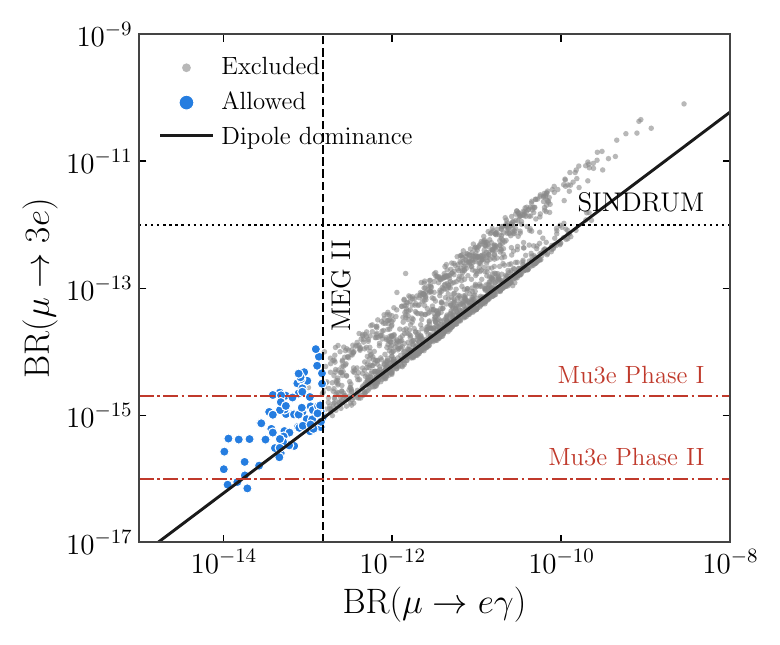}
    \caption{$\text{BR}(\mu\to3e)$ versus $\text{BR}(\mu\to e\gamma)$ in the ZB--FN model. Color code as in Fig.~\ref{fig:LFV_meg}. The solid line corresponds to the dipole relation. The dashed and dotted black lines indicate the current bounds on $\mu\to e\gamma$~\cite{MEGII:2025gzr} and $\mu\to3e$~\cite{SINDRUM:1987nra}, respectively, while the red dash-dotted lines show the expected sensitivities of the two phases of the Mu3e experiment~\cite{Mu3e:2020gyw}.
    \label{fig:LFV_mu3e}}
\end{figure}

Figure~\ref{fig:LFV_mu3e} shows that the dipole relation is a good approximation for most points, although it actually provides a lower bound: non-dipole contributions can enhance $\text{BR}(\mu\to3e)$, and the ratio $\text{BR}(\mu\to3e)/\text{BR}(\mu\to e\gamma)$ ranges between $5\times10^{-3}$ and $5\times10^{-2}$ in our sample. This enhancement is more pronounced for the allowed points, for which $\mu\to e\gamma$ is suppressed. As a result, all the points that satisfy the MEG~II bound lie well below the current bound on $\mu\to3e$, which is therefore less constraining than $\mu\to e\gamma$ at present. However, the situation will change with the Mu3e experiment~\cite{Mu3e:2020gyw}. For the allowed points we find $10^{-16}\lesssim\text{BR}(\mu\to3e)\lesssim10^{-14}$, so about $20\%$ of them lie within the reach of the first phase of Mu3e, with an expected sensitivity of $2\times10^{-15}$, and almost all of them will be tested in its second phase, which aims at $10^{-16}$. Thanks to the enhancement of the non-dipole contributions, $\mu\to3e$ thus becomes a very promising probe of the ZB--FN model, complementary to $\mu\to e\gamma$.

\subsubsection*{The process $\boldsymbol{\tau\to 3\mu}$}

At tree level, $\tau\to3\mu$ is mediated by $k^{\pm\pm}$, with an amplitude proportional to $g_{\mu\tau}g_{\mu\mu}^*\sim\eps^2\simeq0.06$. The tree-level branching ratio is then
\begin{align*}
    \text{BR}(\tau\to3\mu)_{\text{tree}}\sim\frac{\abs{g_{\mu\tau}g_{\mu\mu}^*}^2}{4G_F^2M_k^4}\,\text{BR}(\tau\to\mu\nu\overline{\nu})\sim 1.1\times10^{-6}\abs{\hat{g}_{\mu\tau}\hat{g}_{\mu\mu}^*}^2\left(\frac{\text{TeV}}{M_k}\right)^4 .
\end{align*}
Assuming dipole dominance, the 1-loop contribution is given by
\begin{align}
    \label{eq:1loopTauto3mu}
    \text{BR}(\tau\to3\mu)\simeq\frac{\alpha}{3\pi}\left(\ln{\frac{m_\tau^2}{m_\mu^2}}-3\right)\times\text{BR}(\tau\to\mu\gamma) \, ,
\end{align}
where
\begin{align*}
    \text{BR}(\tau\to\mu\gamma)=\frac{\alpha}{3\pi G_F^2}\,\frac{\eps^4}{M_k^4}\,\abs{\hat{g}_{\mu\mu}}^2\abs{\hat{g}_{\mu\tau}}^2\,\text{BR}(\tau\to\mu\nu\overline{\nu}) \, .
\end{align*}
Numerically,
\begin{align*}
\text{BR}(\tau\to\mu\gamma)\sim3.5\times10^{-9}\abs{\hat{g}_{\mu\mu}}^2\abs{\hat{g}_{\mu\tau}}^2\left(\frac{\text{TeV}}{M_k}\right)^4 \, .
\end{align*}
Using Eq.~\eqref{eq:1loopTauto3mu}, the 1-loop contribution is found to be
\begin{align}
    \text{BR}(\tau\to3\mu)_{\text{1-loop}}\sim 7.2\times10^{-12}\abs{\hat{g}_{\mu\mu}}^2\abs{\hat{g}_{\mu\tau}}^2\left(\frac{\text{TeV}}{M_k}\right)^4 .
\end{align}
Comparing both contributions, the tree-level exchange of $k^{\pm\pm}$ exceeds the 1-loop contribution by about five orders of magnitude. The total branching ratio is therefore determined by the tree-level amplitude, and the experimental bound $\text{BR}(\tau\to3\mu)<1.9\times10^{-8}$~\cite{Belle-II:2024sce} implies $M_k\gtrsim2.8\,\text{TeV}\times\abs{\hat g_{\mu\tau}\hat g_{\mu\mu}}^{1/2}$.

\begin{figure}[t!]
    \centering
    \begin{subfigure}[t]{0.49\textwidth}
        \centering
        \includegraphics[width=\textwidth]{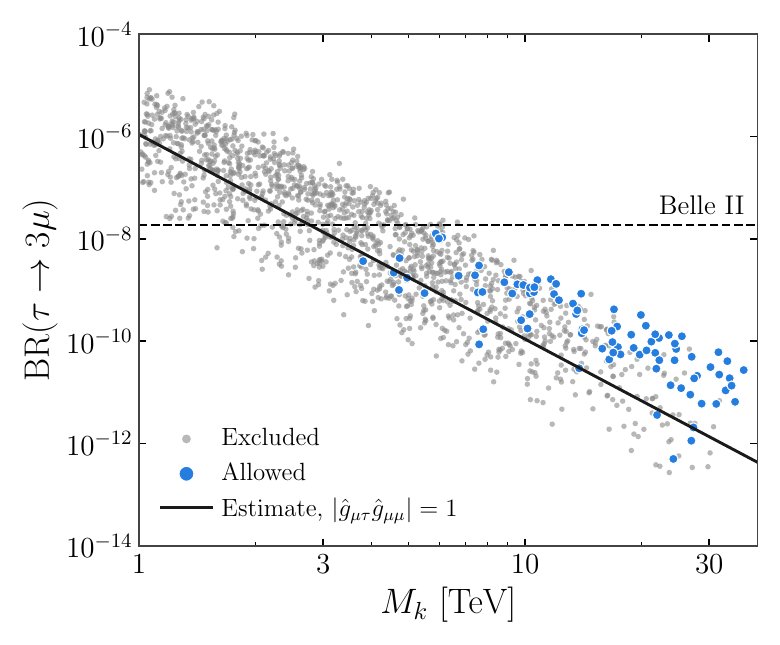}
        \caption{}
        \label{fig:LFV_tau3mu}
    \end{subfigure}
    \hfill
    \begin{subfigure}[t]{0.49\textwidth}
        \centering
        \includegraphics[width=\textwidth]{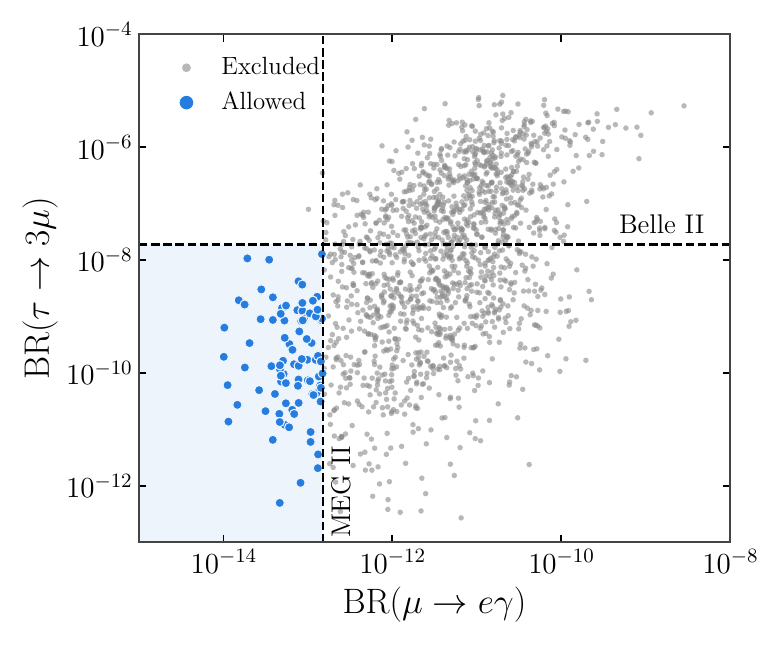}
        \caption{}
        \label{fig:LFV_tau3mu_meg}
    \end{subfigure}
    \caption{Left: $\text{BR}(\tau\to3\mu)$ as a function of $M_k$ in the ZB--FN model. The solid line is the tree-level estimate derived in the text, with the $\mathcal{O}(1)$ coefficients set to one. Right: $\text{BR}(\tau\to3\mu)$ versus $\text{BR}(\mu\to e\gamma)$, with the region allowed by both bounds shaded. Color code as in Fig.~\ref{fig:LFV_meg}. The dashed lines indicate the current bounds on $\tau\to3\mu$~\cite{Belle-II:2024sce} and $\mu\to e\gamma$~\cite{MEGII:2025gzr}.
    \label{fig:LFV_tau}}
\end{figure}

Our numerical results, shown in Fig.~\ref{fig:LFV_tau3mu}, confirm that $\tau\to3\mu$ is accurately described by the tree-level $k^{\pm\pm}$ exchange and scales as $M_k^{-4}$. This process excludes about half of the points of our sample, but most of them are also excluded by $\mu\to e\gamma$. The complementarity between both processes is illustrated in Fig.~\ref{fig:LFV_tau3mu_meg}. Since $\mu\to e\gamma$ is dominated by $h^\pm$ and $\tau\to3\mu$ by $k^{\pm\pm}$, the two branching ratios are only loosely correlated, and together they constrain the masses of both charged scalars. All the points that satisfy the current cLFV bounds have $M_h\gtrsim4.2$~TeV and $M_k\gtrsim3.8$~TeV, and they predict $\text{BR}(\tau\to3\mu)$ between $10^{-12}$ and $2\times10^{-8}$, part of which will be probed by Belle~II.

\section{Conclusions}
\label{sec:conclusions}

The neutrino anarchy hypothesis is usually formulated directly at the level of the light neutrino mass matrix. In this work we have argued that it should instead be applied to the fundamental couplings of a concrete mechanism of neutrino mass generation and we have studied its fate in the Zee--Babu model. We have shown that, even when the Zee--Babu couplings $f$ and $g$ are completely random, the leptonic mixing matrix does not follow the Haar measure of $U(3)$. The double insertion of the charged lepton Yukawa matrix in the 2-loop neutrino mass matrix introduces a fixed hierarchical structure in flavor space that breaks basis independence. Combined with the antisymmetry of $f$, this drives the atmospheric mixing angle to $\sin^2\theta_{23}\to1$, in conflict with observations. Reproducing the observed mixing requires the hierarchy $g_{\tau\tau}/g_{\mu\mu}\sim(m_\mu/m_\tau)^2$, which arises naturally in a Froggatt--Nielsen realization of the model. With a single charge assignment and $\eps\simeq0.24$, the ZB--FN model accounts for the charged lepton mass hierarchy, generates neutrino masses of the correct size for TeV-scale charged scalars and accommodates the observed mixing angles. Its statistical performance is comparable to that of pure anarchy: it is slightly disfavored when only the mixing angles are considered, but it is preferred once the ratio of the mass-squared differences is included, since it favors small values of $r$. The flavor structure also leads to definite phenomenological predictions. The doubly charged scalar decays almost exclusively into same-sign muon pairs, since its cascade decay into $h^\pm h^\pm$ is suppressed even when kinematically open, while $\mu\to e\gamma$ and $\tau\to3\mu$ push the masses of $h^\pm$ and $k^{\pm\pm}$ into the multi-TeV range. Same-sign dimuon searches at the LHC and the next generation of cLFV experiments will therefore probe the parameter space of the model.

More generally, our results show that neutrino anarchy is not a model-independent hypothesis. The universality of its predictions for the mixing angles relies on basis independence, which is preserved only if all the matrices that enter the neutrino mass formula are random. This is the case, for instance, in the type-I seesaw or in the Scotogenic model, where only new couplings and masses are involved and randomizing the fundamental couplings indeed reproduces the Haar measure. In contrast, whenever the neutrino mass matrix involves the masses of SM fermions, their observed hierarchies act as fixed structures in flavor space, inherited by the neutrino mass matrix. The same behavior found here for the Zee--Babu model is therefore expected in other models of this kind. In these scenarios, the large leptonic mixing angles, usually regarded as evidence for the absence of structure in the neutrino sector, may point to the opposite conclusion, namely, that an underlying flavor symmetry is needed to compensate for the hierarchy generated by the charged fermion sector. The question of whether neutrino flavor is governed by randomness or by symmetry thus cannot be addressed without specifying how neutrino masses are generated.

\section*{Acknowledgements}

A.V. acknowledges financial support from the Spanish grants PID2023-147306NB-I00, CNS2024-154524 and CEX2023-001292-S (MICIU/AEI/10.13039/501100011033). I.T. acknowledges support from SECIHTI (including the complementary mobility support program) and thanks IFIC-UV for its warm hospitality during the research stay. The authors acknowledge the use of Claude as an assistant for language editing and for the preparation of some of the figures. The numerical results presented in this work were obtained independently with the dedicated codes described in the text.

\bibliographystyle{utphys}
\bibliography{biblio}

\end{document}